\documentclass{article}

\PassOptionsToPackage{numbers,sort&compress}{natbib}
\usepackage[sglblindworkshop,final]{neurips_2026}
\workshoptitle{ML for Systems}

\makeatletter
\renewcommand{\@noticestring}{%
The 10th Machine Learning for Systems Workshop at Neurips 2026, Sydney, Australia%
}
\makeatother

\usepackage[utf8]{inputenc}
\usepackage[T1]{fontenc}
\usepackage{amsmath}
\usepackage{amssymb}
\usepackage{booktabs}
\usepackage{graphicx}
\usepackage{xcolor}
\usepackage{microtype}
\usepackage{url}
\usepackage[hypertexnames=false]{hyperref}
\usepackage{float}

\hypersetup{hidelinks}
\title{
What Does a Local RL Controller Add to a
System-Level Prefetch Coordinator?
}

\author{
Tushar Dhananjay Kale\textsuperscript{1}
\qquad\qquad
Soma N. Ghosh\textsuperscript{1}
\\[2pt]
\textsuperscript{1}Department of Computer Science and Engineering,
COEP Technological University
\\
Pune, India
\\
\texttt{kaletd25.comp@coeptech.ac.in}
\qquad
\texttt{gsn.comp@coeptech.ac.in}
}

\begin{document}

\maketitle


\begin{abstract}
Athena coordinates a data prefetcher and off-chip predictor at the
system level using global signals and Q-value-driven external
aggressiveness control. We study when an independent local RL controller
has a useful performance lever inside the selected prefetcher. We adapt
sBerti, a DPC4~2026 prefetcher, to Athena's L2C interface, add a direct
cache-side prefetch-quality term to Athena's reward, and embed a local
SARSA degree controller inside sBerti. In a matched final-build
\texttt{milc} control, the reward term alone changes IPC by only
$+0.06\%$ with overlapping three-run ranges. The local controller,
however, improves IPC by $+1.9\%$ on \texttt{milc} and $+5.8\%$ on
\texttt{leslie3d} at the primary $K{=}5$ setting; \texttt{leslie3d}
reaches $+8.3\%$ at $K{=}20$ in sensitivity analysis. Three other
workloads improve local prefetch accuracy without a robust IPC gain for
distinct reasons. The central lesson is that improving a component-level
quality metric does not guarantee system-level improvement; the active
bottleneck determines whether the local controller has a useful lever.
\end{abstract}

\noindent\textbf{Keywords:} Hardware Prefetching, Reinforcement Learning,
Cache Prefetch Control, Hierarchical RL, SARSA, Prefetch Aggressiveness,
Memory Bandwidth, Bottleneck Taxonomy, Online Learning, Computer Architecture

\section{Introduction}

Hardware prefetchers reduce memory latency by predicting future cache
misses. Athena~\cite{athena} performs \emph{system-level} coordination:
it controls prefetcher/Off-Chip Predictor participation and derives an
external degree from Q-value confidence using global system state.
Pythia~\cite{pythia} instead embeds RL inside a prefetcher to select
addresses.

We study a different question: when does an \emph{independent local
learning process}, using component-local prefetch accuracy and internal
depth, provide useful control beneath Athena, and when does improving its
local objective fail to improve IPC?

We make three contributions. First, we port sBerti
(DPC4~2026~\cite{dpc4,sberti}) to Athena's L2C interface, add a
\texttt{PREFETCH\_ACC} reward component, and embed a SARSA agent with a
256-byte Q-table to cap sBerti's internal depth. Second, controlled
experiments identify three distinct conditions under which local quality
improves without robust IPC improvement. Third, short/long-run
variability motivates 50M, multi-run range comparisons for headline
claims.

\section{Background}

Athena already includes prefetch accuracy in its
\emph{state} and performs external aggressiveness control. Our Layer~1
instead adds prefetch quality directly to Athena's \emph{reward}, while
Layer~3 introduces a separate internal degree cap.

sBerti~\cite{sberti} combines Berti~\cite{berti} with Smart Stride. Our proposed approach built on Athena 
port replaces direct \texttt{prefetch\_line} issue with vector
return, hardware cycle time with a software counter, removes
prefetch-queue occupancy checks, and moves the design from L1D to L2C.
The core Berti+Smart-Stride logic is preserved; this is an adapted L2C
port, not a bit-identical DPC4 reproduction.

Prior work spans coordinated prefetch control~\cite{hpac},
learning-based and multi-agent hardware control~\cite{mab,rlcopref,micromama},
neural prefetching~\cite{voyager,pathfinder,tlite}, and online RL for
memory/storage management~\cite{sibyl}; broader surveys summarize
learning-based caching and tiering~\cite{survey}. Our focus is narrower:
the control-scope interaction between an existing system-level
coordinator and an independent component-local degree learner.


\begin{figure}[!t]
    \centering
    \includegraphics[
        width=0.91\linewidth,
        keepaspectratio
    ]{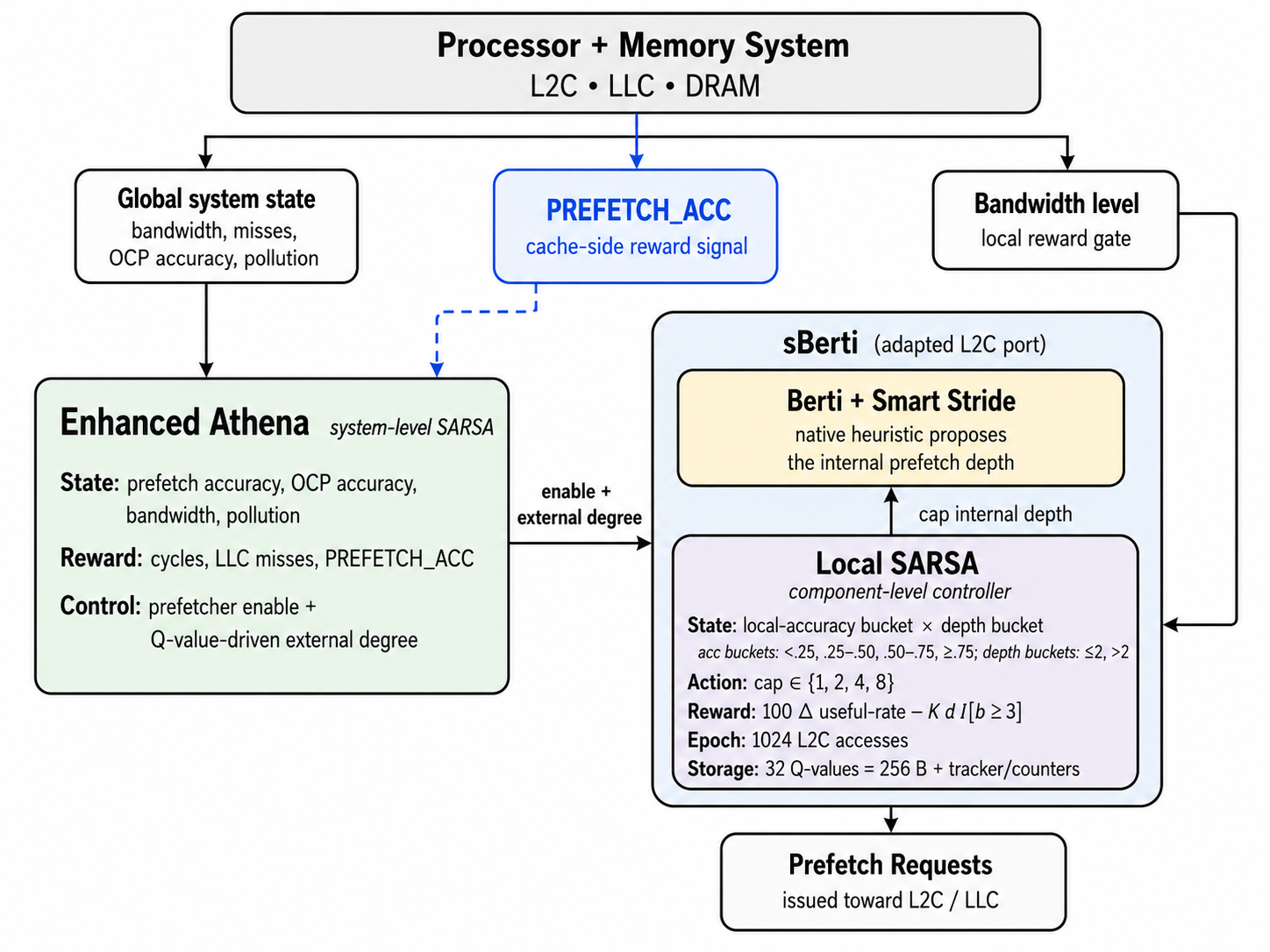}

    \caption{
    Proposed Two-Level RL Prefetch Control Architecture.
    }
    \label{fig:arch}
\end{figure}

\section{Design}

Figure~\ref{fig:arch} shows the two control scopes. Athena provides
system-level enable and external-degree control. A separate local SARSA
inside sBerti caps internal depth from local accuracy/depth state.
\texttt{PREFETCH\_ACC} contributes to Athena's reward, while bandwidth
also gates the local reward. The controllers use separate Q-tables,
rewards, policies, and actuation scopes.

\refstepcounter{subsection}
\vspace{0.5em}
\noindent\thesubsection\quad Layer 1: PREFETCH\_ACC Reward
\vspace{0.3em}

We add
$R^{\mathrm{corr}}\mathrel{+}=
w\,\Delta\texttt{PREFETCH\_ACC}$,
with \texttt{PREFETCH\_ACC} computed at L2C and $w{=}0.02$.
On matched final-build \texttt{milc}, Original Athena+sBerti has mean
IPC 0.42071 (0.41916--0.42310) and Enhanced Athena+sBerti 0.42097
(0.41820--0.42398): only $+0.06\%$, with overlapping ranges. We
therefore claim no standalone IPC benefit for Layer~1; its role is to
put direct prefetch-quality feedback into Athena's reward.

\refstepcounter{subsection}
\vspace{0.5em}
\noindent\thesubsection\quad Layer 2: sBerti Port
\vspace{0.3em}

Table~\ref{tab:fourstep} isolates the matched \texttt{milc} progression.
The adapted sBerti port is $+0.77\%$ over Pythia under Original Athena,
but this comparison does not isolate whether the difference comes from
predictor logic, L2C placement, or another port-specific factor.
Holding sBerti fixed, Layer~3 adds $+1.88\%$ over Enhanced Athena+sBerti;
the complete configuration is $+2.74\%$ over Original Athena+Pythia.

\begin{table}[H]
\centering
\small
\setlength{\tabcolsep}{3.5pt}

\caption{
Matched \texttt{milc} progression (50M, 3 runs).
$\Delta$ is versus Original Athena+Pythia; $\dagger$ denotes
non-overlapping ranges versus that baseline.
}

\label{tab:fourstep}

\begin{tabular}{@{}lccc@{}}
\toprule
\textbf{Config} & \textbf{Mean} & \textbf{Range} & \textbf{$\Delta$} \\
\midrule

Orig. Athena + Pythia
& .41748 & .41613--.41825 & --- \\

Orig. Athena + sBerti
& .42071 & .41916--.42310 & $+.77\%^\dagger$ \\

Enh. Athena + sBerti
& .42097 & .41820--.42398 & $+.84\%$ \\

Enh. + sBerti + L3
& .42890 & .42818--.42954 & $+2.74\%^\dagger$ \\

\bottomrule
\end{tabular}
\end{table}

\refstepcounter{subsection}
\vspace{0.5em}
\noindent\thesubsection\quad Layer 3: Local SARSA Degree Control
\vspace{0.3em}

sBerti's depth reacts to lateness rather than waste. On \texttt{milc},
natural depth reaches 8 in 93\% of triggers while accuracy is only
0.171. We therefore cap internal depth with:

\begin{table}[H]
\centering
\small
\caption{Local SARSA controller configuration.}
\label{tab:local-sarsa}

\begin{tabular}{@{}ll@{}}
\toprule
State &
accuracy buckets $(<.25,\ .25\!-\!.50,\ .50\!-\!.75,\ \ge.75)$
$\times$ cap buckets $(\le2,\ >2)$ $=8$ \\
Action & cap $\in\{1,2,4,8\}$ \\
Reward & $100\,\Delta u-Kd\,\mathbb{I}[b\ge3]$ \\
Update & SARSA, $\alpha=.5$, $\gamma=.6$, $\epsilon=0$;
1024 L2C accesses/epoch \\
Storage & 32 double Q-values $=256$ B; + tracker/counters \\
\bottomrule
\end{tabular}
\end{table}

In Table~\ref{tab:local-sarsa}, $u$ is the useful-prefetch count divided
by the number of L2C accesses in the epoch. Additional state is a
64-entry outcome tracker and small counters; we avoid an unverified
byte-exact total. Zero-initialised ties at $\epsilon=0$ initially select
degree~1, motivating the $\epsilon=5\%$ robustness test below. RL-OFF
retains sBerti's native depth heuristic; RL-ON adds only this local
controller. Athena's external degree and the local cap compose serially.

\section{Evaluation Methodology}

We use ChampSim~\cite{champsim}, five SPEC CPU2006~\cite{spec06} DPC3
traces~\cite{dpc3}
(\texttt{milc}, \texttt{lbm}, \texttt{leslie3d}, \texttt{mcf},
\texttt{perlbench}), SHiP~\cite{ship} LLC replacement, 3.2\,GB/s DRAM,
single-core execution, 10M warmup, and 50M simulation.

We first evaluated $K\in\{0.5,5\}$ and fixed $K=5$ as the primary
setting \emph{before} the later $K\in\{10,20,50\}$ sensitivity sweep.
An earlier 5M Original-Athena+Pythia \texttt{milc} experiment gives
0.38923/0.38276/0.38431 (${\sim}1.7\%$ span), whereas the final-build
50M control gives 0.41613/0.41805/0.41825 (${\sim}0.51\%$). We also
observed sign changes between short and long runs during development;
headline claims therefore use 50M, at least three runs, and require
non-overlapping RL-ON/RL-OFF ranges for a clear win.

The matched \texttt{milc} ablation uses one final-build batch.
Other Table~\ref{tab:main} workloads come from separately validated
$K$-sweep batches, so cross-row differences are not used to isolate
implementation changes. The five-trace study is mechanism-focused rather
than broad benchmark coverage.

\section{Results}

\begin{table}[H]
\centering
\small
\setlength{\tabcolsep}{2.8pt}

\caption{
Primary $K=5$ results (50M, 3 runs).
$\dagger$: non-overlapping RL-ON/RL-OFF ranges.
$\ddagger$: positive mean but no robust effect because the broader
$K$ sweep is non-monotonic and ranges overlap.
}

\label{tab:main}

\begin{tabular}{@{}lcccc@{}}
\toprule
\textbf{Workload}
& \textbf{RL-OFF (range)}
& \textbf{RL-ON (range)}
& \textbf{$\Delta$}
& \textbf{Acc.} \\
\midrule

\texttt{ls3d}
& 1.5237 (1.513--1.529)
& 1.6122 (1.595--1.645)
& $+5.81\%^\dagger$
& $.311{\to}.451$ \\

\texttt{milc}
& .4210 (.418--.424)
& .4289 (.428--.430)
& $+1.88\%^\dagger$
& $.171{\to}.940$ \\

\texttt{mcf}
& .0820 (.081--.083)
& .0830 (.082--.084)
& $+1.15\%^\ddagger$
& $.008{\to}.026$ \\

\texttt{perl}
& 1.4909 (1.4908--1.4910)
& 1.4917 (1.4914--1.4919)
& $+.06\%$
& $.119{\to}.277$ \\

\texttt{lbm}
& .2359 (.234--.238)
& .2345 (.234--.235)
& $-.58\%$
& $.498{\to}.879$ \\

\midrule

\multicolumn{5}{l}{
\textit{\texttt{leslie3d}, $K=20$:}
1.6498 (1.645--1.653), $+8.27\%^\dagger$
} \\

\bottomrule
\end{tabular}
\end{table}

Layer~3 yields clear gains on \texttt{milc} ($+1.88\%$) and
\texttt{leslie3d} ($+5.81\%$); sensitivity reaches $+8.27\%$ on
\texttt{leslie3d} at $K=20$. On \texttt{milc}, accuracy rises from
about .17 to .94 and degree~1 appears in 990/1001 epochs. The same code
instead favors degree~4 on \texttt{lbm} before gating (374/416 epochs),
showing that the policy is not mechanically fixed to degree~1.

For explicit exploration, $\epsilon=5\%$ \texttt{milc} runs obtain
0.42932/0.42934/0.42873 (mean 0.42913; range 0.42873--0.42934), versus
RL-OFF mean 0.42097 and range 0.41820--0.42398: $+1.94\%$ with
non-overlapping ranges. Accuracy remains 0.927/0.924/0.939, and two runs
use degree~1 for only 750/745 epochs while retaining essentially the
same IPC.

\subsection{Bottleneck Taxonomy}
\begin{table}[H]
\centering
\small
\setlength{\tabcolsep}{4pt}

\caption{
Controlled \texttt{lbm} sweep (3 runs each): accuracy rises
$.498{\to}.879$; the dominant degree shifts from 4 at $K=.5$ to 1 at
$K=5$; IPC ranges overlap.
}

\label{tab:lbm}

\begin{tabular}{@{}lcccc@{}}
\toprule
\textbf{Config}
& \textbf{Acc.}
& \textbf{Deg.}
& \textbf{IPC}
& \textbf{Range} \\
\midrule

RL-OFF
& .498 & mixed & .2359 & .234--.238 \\

$K=.5$
& .740 & 4 & .2344 & .232--.237 \\

$K=5$
& .879 & 1 & .2345 & .234--.235 \\

\bottomrule
\end{tabular}
\end{table}

Table 4 shows the controlled lbm sweep. Prefetch accuracy improves from 0.498 to 0.879 and
the dominant degree shifts from 4 to 1, but IPC remains unchanged. This
is consistent with a bandwidth-limited case, where improving prefetch
quality alone does not remove the system bottleneck.

For \texttt{mcf}, baseline accuracy is only 0.008, so sBerti finds very
little useful prefetch opportunity. The broader $K$ sweep is
non-monotonic with overlapping ranges, indicating no robust performance
effect.

For \texttt{perlbench}, the Smart-Stride path is rarely active and the
local learner completes only 0--6 epochs in 50M instructions. The
controller therefore has almost no opportunity to influence execution.

\emph{Together, these cases show that local learning helps only when its action can affect the active system bottleneck: bandwidth saturation, absent predictability, and an inactive trigger path each block it for a different reason.}

\subsubsection*{Future Work and Conclusion}

The evaluation is limited to five single-core traces, separate validated
batches outside the matched \texttt{milc} control, no direct
HPAC~\cite{hpac}/MAB~\cite{mab} comparison, and workload-dependent
$K$. Broader traces, multicore evaluation, additional baselines, and
online $K$ adaptation are future work.

The central result is not that two RL agents are inherently better than
one: local learning helps only when its finer-grained action has leverage
over the active bottleneck. Layer~1 alone provides no robust
\texttt{milc} IPC gain, whereas Layer~3 produces the clear positive
cases and the negative workloads expose three distinct limits of local
control.


\end{document}